\documentclass{article}

\usepackage{arxiv}

\usepackage[utf8]{inputenc} 
\usepackage[T1]{fontenc}    
\usepackage{hyperref}       
\usepackage{url}            
\usepackage{booktabs}       
\usepackage{amsfonts}       
\usepackage{nicefrac}       
\usepackage{microtype}      
\usepackage{graphicx}
\usepackage{listings}
\usepackage{natbib}
\usepackage{doi}
\usepackage{xcolor}

\title{The BESSER method: a Low-Code Workflow for Reliable Agentic Development}

\date{December 2026}

\author{{Iv\'an Alfonso}\\
	Luxembourg Institute of\\
    Science and Technology\\
	Luxembourg \\
	\texttt{ivan.alfonso@list.lu} \\
    \And
	{Jordi Cabot} \\
	Luxembourg Institute of\\
    Science and Technology\\
	and University of Luxembourg\\
	Luxembourg \\
	\texttt{jordi.cabot@list.lu} \\
    \And
	{Renaud Pawlak} \\
	Luxembourg Institute of\\
    Science and Technology\\
	Luxembourg \\
	\texttt{renaud.pawlak@list.lu} \\
    \And
	{Armen Sulejmani} \\
	Luxembourg Institute of\\
    Science and Technology\\
	Luxembourg \\
	\texttt{armen.sulejmani@list.lu}
}

\renewcommand{\shorttitle}{The BESSER method: a Low-Code Workflow for Reliable Agentic Development}

\hypersetup{
pdftitle={The BESSER method: a Low-Code Workflow for Reliable Agentic Development},
pdfsubject={Computer science},
pdfauthor={Ivan Alfonso, Jordi Cabot, Renaud Pawlak, Armen Sulejmani},
pdfkeywords={Low-code, Model-driven engineering, Large language models, Agentic development, Coding agents, Code generation},
}

\begin{document}
\maketitle

\begin{abstract}
	Low-code platforms generate reliable code from models, but their modeling languages cannot express every requirement and require some technical expertise,
	whereas LLM-based coding agents can implement any requirement from natural language inputs at the cost of predictability and tokens.
	We present a workflow for hybrid agentic low-code development that generates deterministically everything the application models can express, 
	and delegates only the remainder to a coding agent.
	An agent turns the user's requirements in natural language into reviewable models and a generation request, 
	gap analysis matches this request against the capabilities of a library of generators, deterministic generation produces the baseline of the application, 
	and the agent complements it with the functionality that the generators do not cover.
	To support gap analysis, we define a metamodel for generation requests that describes the requested components,
	capabilities and technology constraints in the same terms as the capabilities of the generators.
	We explore workflow extensions to accommodate change requests, with an incremental regeneration that preserves the code written by the agent, 
	and with a loop that turns recurring agentic solutions into new generators.
	We implement the workflow in the open-source BESSER low-code platform, with traceability from the requirements to the code.
	In ten applications built with it, 68\% of the application code was produced by deterministic generation, and up to 94\% when the screens were also modeled.
\end{abstract}


\section{Introduction}

Software development is undergoing a rapid shift driven by two largely independent lines of automation.
On the one hand, \emph{low-code} and model-driven engineering platforms let developers specify an application through domain-specific models and rely on deterministic generators to produce executable applications.
Although less expressive and flexible than natural language, their broad adoption relies on their ability to produce reliable, efficient, and predictable applications \citep{bucaioni2022modelling,sahay2020lowcode}.
Commercial (e.g.~Mendix, OutSystems and Microsoft Power Apps \citep{bucaioni2022modelling}) and open-source (e.g.~BESSER \citep{alfonso2024besser}) low-code platforms (LCPs) have made this style of development increasingly extensible,
 offering structural, GUI, and agent modeling perspectives together with deterministic backend and frontend generators that produce, for instance, a persistence layer, a REST API, and a React frontend from the same set of models \citep{alfonso2024besser,alfonso2026lowcode}.
On the other hand, the recent progress of \emph{Large Language Models} (LLMs) has given rise to coding agents that can process a natural-language task description (requirements) and autonomously produce an end-to-end application \citep{SurveyCodeGeneration,pujar2026code}.
While agentic code development improves flexibility and expressiveness, it does so at the cost of the reliability and predictability of the produced code \citep{jimenez2023swebench,openai2024swebenchverified}.
It also makes the application harder to understand: an agent can produce in minutes more code than a developer can carefully read, so the application tends to become a black box for the people who are responsible for it.

To leverage both approaches, a third, less studied paradigm has emerged: \emph{hybrid agentic low-code development}, in which an LLM-based modeling agent produces the software models consumed by deterministic generators, and a coding agent is reserved for the functionality and integration work that the LCP cannot cover, such as third-party service integration.
This hybrid approach is a natural candidate for combining the reliability of deterministic generation with the flexibility of agentic coding.
It also opens the black box: the models are the input of the generators, but also a view of the application that is much smaller than the code, in which developers can see, discuss and correct what the AI is building.
The open question is how to combine the two so that each does the work it is best suited for, both when an application is first generated and as it evolves. 
This paper aims to answer this question by proposing the BESSER method, a structured workflow for hybrid agentic low-code development that could be adopted by both researchers and practitioners in the field.

In this sense, this paper makes three main contributions.
\begin{enumerate}
    \item \textbf{A workflow for combining low-code and agentic development.}
    We define when to use deterministic generators and when to delegate uncovered requirements to a coding agent, with the goal of maximizing application quality and minimizing generation cost.
    Our workflow uses application models through which developers understand and control what is built, lets the coding agent assess its work against the requirements, and keeps the models aligned with the delivered code.
    A feedback loop allows reusable solutions from agentic generation to become generators for later development iterations.

    \item \textbf{A domain-specific metamodel for generation requests.}
    Each software generation request is represented by a configuration specification that conforms to this metamodel. 
    This enables systematic analysis of what can be generated deterministically and what requires agentic intervention and a better allocation of tasks between the two approaches.
    The configuration specifies the components to generate, the target technology stack, and the libraries to use or avoid, distinguishing mandatory requirements from preferences.
    The metamodel supports gap analysis in our workflow and can also be used in other approaches that combine low-code generation with agentic development.

    \item \textbf{Implementation and evaluation on BESSER.}
    We describe how the method is realized in the BESSER platform, available as open-source software, and measure the share of deterministically generated code in ten applications built with it.
\end{enumerate}

The rest of the paper is structured as follows.
Section~\ref{sec:background} introduces the three development approaches.
Section~\ref{sec:core-workflow} presents the core workflow for generating an initial application.
Section~\ref{sec:formalizing-gap-analysis} formalizes how generation requests are matched against generator capabilities to identify gaps.
Section~\ref{sec:extended-workflow} extends the workflow to subsequent changes and shows how the generator library can grow as the project evolves.
Section~\ref{sec:implementation} describes how the method is realized in BESSER, including how its runs are traced from the requirements to the code.
Section~\ref{sec:evaluation} presents the evaluation, and Section~\ref{sec:discussion} discusses the implications and limitations of the workflow and presents a roadmap of future challenges.
Section~\ref{sec:related-work} reviews related work, and Section~\ref{sec:conclusion} concludes the paper.

\section{Background}
\label{sec:background}

We distinguish three ways to turn natural-language requirements into an executable application: pure low-code, pure agentic, and hybrid agentic low-code development.
They differ in how they use application models and how they divide code generation between deterministic generators and coding agents.

\subsection{Pure low-code development}

In low-code development, as in model-driven engineering (MDE), models are primary development artifacts from which executable software can be systematically derived.
Low-code platforms (LCPs) provide modeling abstractions that let developers specify aspects of an application at a higher level of abstraction than general-purpose programming languages.
Depending on the platform, these abstractions can cover data structures, user interfaces, business rules, workflows, and integrations \citep{cabot2024low}.

In pure low-code development, a human modeler translates the requirements into models supported by the selected LCP.
The platform's rule-based generators then produce the application code from those models.
Generation is deterministic for a fixed set of models and generator settings, and the platform's modeling and generation capabilities determine which requirements it can implement automatically.

\subsection{Pure agentic development}

In pure agentic development, an LLM-based coding agent receives the natural-language requirements and generates the application directly.
The agent may create source code, database schemas, configuration files, and tests.
It can also inspect the codebase, use tools, run tests, and revise its implementation based on the results.

The agent may create an internal specification to guide its work.
Application code is produced by the agent, and independent runs can yield different implementations from the same requirements.

\subsection{Hybrid agentic low-code development}

Hybrid agentic low-code development combines agentic development with deterministic model-to-code generation.
An LLM-based agent analyzes the requirements and creates application models that capture what can be expressed through the platform's modeling abstractions.
The platform's generators then produce the corresponding application artifacts.

A coding agent addresses requirements that the available models or generators cannot cover.
It integrates the additional code with the generated application.
This division makes the supported parts reproducible from the same models while retaining the flexibility to implement functionality beyond the platform's scope.
This is the approach we follow in this paper, which proposes a concrete workflow for it.

\section{Core Workflow for Initial Application Generation}
\label{sec:core-workflow}

This section presents the core workflow of our proposal, which produces an initial application from a natural-language request in a frugal way.
The workflow generates deterministically everything that the application models can express, and delegates to the coding agent only the requirements that the models or the generators cannot cover.
LLMs remain necessary in several steps, such as model creation and agentic generation, so the workflow still consumes tokens.
However, the code produced by the generators does not have to be written by an LLM, which reduces token consumption with respect to pure agentic development and makes a larger part of the application reproducible.
Overall, we expect the process to consume far fewer tokens, which reduces its cost and makes it more frugal.

\subsection{Overview}

\begin{figure}
    \centering
    \includegraphics[width=1\linewidth]{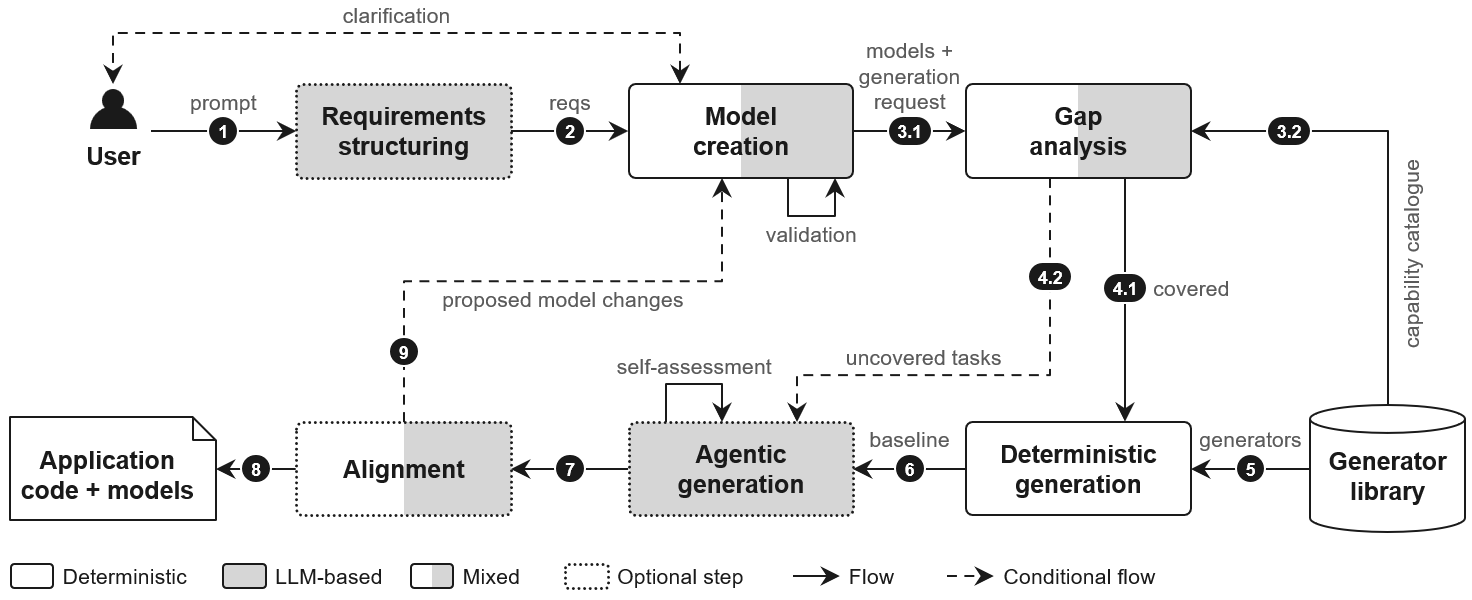}
    \caption{Core workflow for generating an initial application.}
    \label{fig:core-workflow}
\end{figure}

Figure~\ref{fig:core-workflow} shows the workflow.
The upper part covers the specification of the application, from the user's prompt to the application models, the generation request, and the decision of which parts the generators cover.
The lower part covers the generation of the application, first deterministic and then complemented with agentic generation, and ends with the delivery of the application code together with its models.
The numbers on the arrows indicate the order of the steps, and flows that share a number, such as 4.1 and 4.2, belong to the same step.

Steps are deterministic, LLM-based, or mixed when an LLM works together with deterministic procedures that check or complete its output.
Optional steps are skipped when they are not needed, and conditional flows are followed only when their condition holds.
The workflow does not prescribe who performs each step.
A single agent can orchestrate the whole workflow, or several agents can each be in charge of some of its tasks, calling the deterministic steps, such as model validation and generation, as tools.
All generators are kept in a \emph{generator library}, where each generator declares the capabilities it provides.
Together, these declarations form the \emph{capability catalogue} used by gap analysis.

\subsection{Requirements structuring and model creation}

The user describes the application in natural language (1).
The optional \emph{requirements structuring} step uses an LLM to turn this description into a structured list of requirements (2), and can be skipped when the user already provides them in this form.

\emph{Model creation} then derives the application models from the requirements, for instance a class diagram for the domain and a GUI model for the screens.
A modeling agent proposes the models, and a deterministic validator checks them.
The agent revises the models until they pass validation, as shown by the reflexive \emph{validation} flow, and asks the user for clarification when the requirements are ambiguous or incomplete.
Model creation is also the main point of human control in the workflow, since the models are much smaller than the code generated from them and can be reviewed and edited before any code is produced.
At this point, developers see how the agent understood their request, and they can correct a misunderstanding in the models instead of discovering it later in the code.

Besides the models, this step produces a \emph{generation request} (3.1) that describes the components to generate, the target technology stack, the libraries to use or avoid, and the requirements that the models cannot express.
The generation request conforms to the metamodel presented in Section~\ref{sec:formalizing-gap-analysis}.

\subsection{Gap analysis}

\emph{Gap analysis} decides which parts of the request are generated deterministically and which parts are left to the coding agent.
It compares the models and the generation request (3.1) with the capability catalogue of the generator library (3.2).
The parts covered by a generator are passed to deterministic generation (4.1), while the remaining ones become \emph{uncovered tasks} for agentic generation (4.2).
Since generators and requests are described with the same vocabulary, most of this comparison can be done deterministically, and an LLM is only needed to decide whether a free-text requirement is covered by a capability.
Section~\ref{sec:formalizing-gap-analysis} details how requests are matched against generator capabilities and how gaps are identified.

\subsection{Deterministic generation}

\emph{Deterministic generation} runs the selected generators (5) on the models to produce the \emph{baseline} of the application (6), for instance the persistence layer, the REST API and the screens of a web application.
This step does not involve any LLM, and the same models and generator settings always yield the same code.
It is therefore where we expect the workflow to save tokens with respect to pure agentic development, and the savings to grow with the share of the application that the generators cover.
When no generator supports the requested stack, there is no baseline and the whole application is left to agentic generation.

\subsection{Agentic generation}

In \emph{agentic generation}, a coding agent implements the uncovered tasks (4.2) on top of the baseline (6), for instance complex business rules that the models cannot express or the generators do not support.
This is usually the step where most of the tokens of the workflow are spent, since the agent has to explore the baseline, write the missing code, and check it.
The agent complements the generated code instead of replacing it, so that the generated parts keep their quality and can be regenerated later.
Before finishing, the agent assesses its own work against its tasks and the requirements, for instance by running the application and its tests, and continues until it considers every task complete (reflexive \emph{self-assessment} flow).
This step is skipped when gap analysis finds no uncovered task.

\subsection{Alignment}

During agentic generation, the coding agent may implement in code a behavior that the modeling languages could express, or modify the generated code in ways that the models no longer reflect.
\emph{Alignment} compares the resulting code (7) with the models to keep both consistent, since the models must remain the reference of the application for later changes (Section~\ref{sec:extended-workflow}).
Full alignment would require reverse engineering the agent's code into models, which cannot be automated in general.
The step therefore combines an LLM, which analyzes the changes made by the agent, with deterministic procedures that locate these changes in the code, and it proposes model changes instead of applying them directly.
The proposed model changes (9) return to model creation, where they are validated and reviewed like any other change of the models.
Once accepted, the corresponding code is produced by the generators in later generations rather than by the agent.
Alignment is needed only when agentic generation has written code.

Finally, the workflow delivers the application code together with its models (8).
These models let developers understand what has been built without reading all the code, and, since the generated code derives from them, they describe it faithfully, unlike documentation written separately. They are also the starting point of the extended workflow presented in Section~\ref{sec:extended-workflow}.

\section{Formalizing Gap Analysis}
\label{sec:formalizing-gap-analysis}

A key component in the workflow is the automatic gap analysis process, in charge of identifying the gaps between the requested capabilities and constraints of the application and the capabilities provided by the available generators.
This requires first to formalize the request itself in a structured (and machine-readable) way that can be compared against the capabilities of the generators.
This section presents the domain-specific language (DSL) we propose to represent generation requests and then we discuss how it supports automatic mapping to deterministic generators during gap analysis.

\subsection{Generation Request Configuration}

\begin{figure}[htbp]
    \centering
    \includegraphics[width=\linewidth]{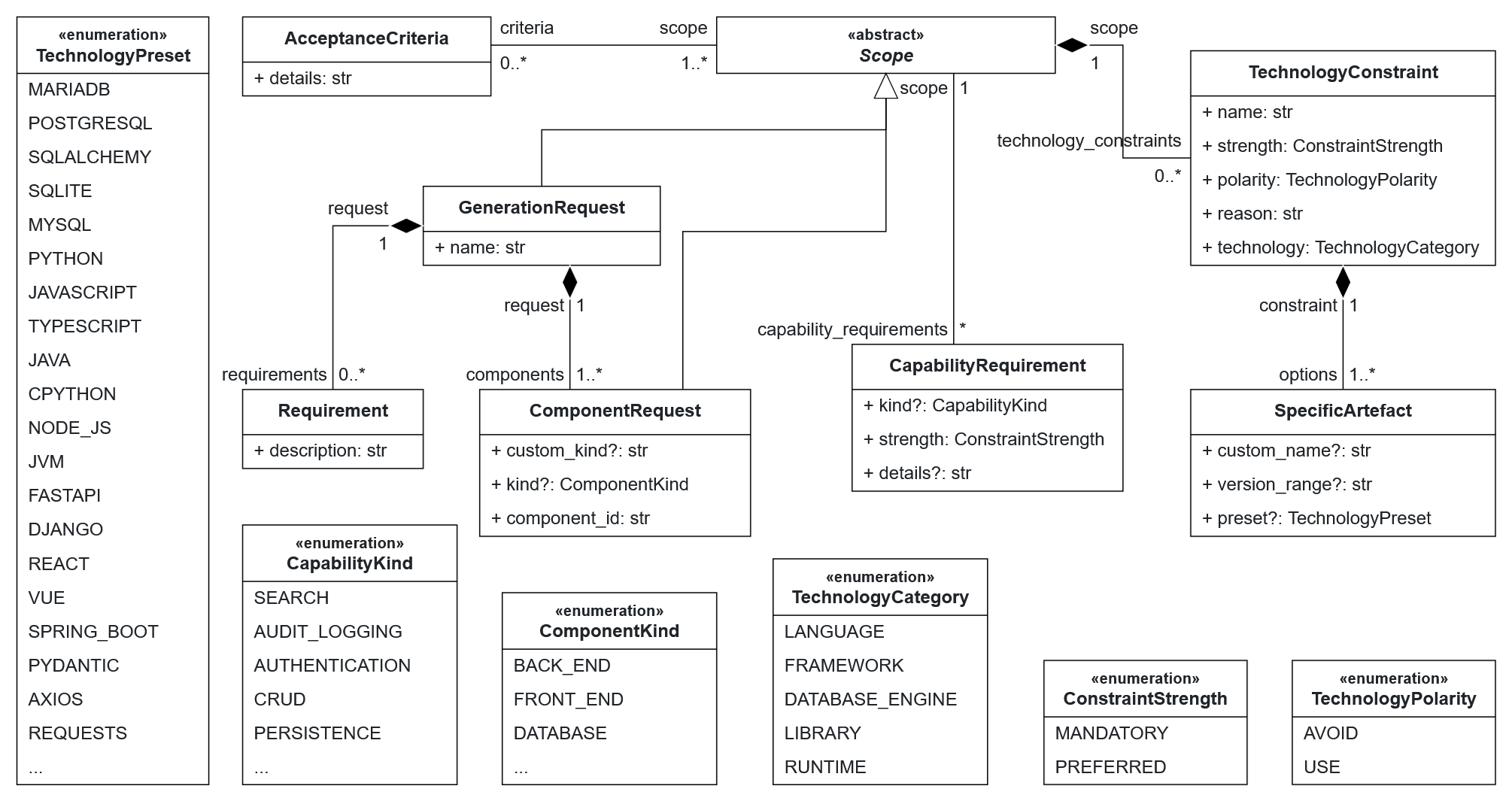}
    \caption{Generation request metamodel.}
    \label{fig:generation-request-metamodel}
\end{figure}

A generation request is an instance of the generation request metamodel, stored as a configuration file.
The metamodel defines how to describe the requested components and their constraints so that gap analysis can compare them with generator capabilities.
Figure~\ref{fig:generation-request-metamodel} shows the metamodel, and Listing~\ref{lst:generation-request-example} gives an example configuration for the back end, database and web front end of a hotel booking application, with two requirements.

The root of the metamodel is \texttt{GenerationRequest}, which names the application and groups one or more \texttt{ComponentRequest}s.
Each component has an identifier and a kind, either a predefined \texttt{ComponentKind} such as \texttt{BACK\_END}, \texttt{FRONT\_END} or \texttt{DATABASE}, or a custom kind for components that the enumeration does not include.
As an illustrative example, the request of Listing~\ref{lst:generation-request-example} asks for three components, the \texttt{booking-api} back end, the \texttt{booking-db} database and the \texttt{booking-ui} front end.

Both the request and its components are \texttt{Scope}s, so capability requirements, technology constraints and acceptance criteria can apply to the whole application or to a single component.
A \texttt{CapabilityRequirement} asks for a predefined functionality of a \texttt{CapabilityKind}, such as \texttt{CRUD}, \texttt{SEARCH} or \texttt{AUTHENTICATION}, and can add details in free text.
In the example, the back end and the front end both require \texttt{CRUD}.
An \texttt{AcceptanceCriteria} states in free text a condition that the generated application must satisfy, and can be shared by several scopes.

A \texttt{TechnologyConstraint} restricts the technologies of a scope.
Its \texttt{technology} attribute gives the category of technology it concerns (language, framework, database engine, library or runtime), its polarity states whether this technology must be used or avoided, and its reason documents the choice.
The acceptable technologies are listed as \texttt{SpecificArtefact} options, any of which satisfies the constraint.
Each option refers to a \texttt{TechnologyPreset} and can be restricted to a version range.
The example thus requires FastAPI 0.115.12 for the back end and React~18 for the front end, and accepts either PostgreSQL or MariaDB for the database.

Capability requirements and technology constraints have a strength, \texttt{MANDATORY} when the generated application must satisfy them and \texttt{PREFERRED} when they only express a preference.
Finally, \texttt{Requirement}s capture in natural language what the other elements cannot express.
They belong to the request rather than to a component, since a requirement may involve several components.

\begin{lstlisting}[
    basicstyle=\small\ttfamily,
    breaklines=true,
    keepspaces=true,
    showstringspaces=false,
    alsoletter={-:},
    caption={Example generation request for a hotel booking application.},
    label={lst:generation-request-example}
]
{
  "name": "Hotel booking",
  "requirements": [
    {
      "description": "A receptionist confirms a pending booking, or cancels a pending or confirmed one; any other status change is rejected."
    },
    {
      "description": "A room cannot be booked twice for overlapping dates; cancelled bookings are ignored."
    }
  ],
  "components": [
    {
      "component_id": "booking-api",
      "kind": "BACK_END",
      "capability_requirements": [
        {
          "kind": "CRUD",
          "strength": "MANDATORY"
        }
      ],
      "technology_constraints": [
        {
          "name": "Require FastAPI",
          "technology": "FRAMEWORK",
          "reason": "Keep the API on the chosen back-end framework.",
          "polarity": "USE",
          "strength": "MANDATORY",
          "options": [
            {
              "preset": "FASTAPI",
              "version_range": "==0.115.12"
            }
          ]
        }
      ]
    },
    {
      "component_id": "booking-db",
      "kind": "DATABASE",
      "technology_constraints": [
        {
          "name": "Use a supported database",
          "technology": "DATABASE_ENGINE",
          "reason": "Either database fits the deployment environment.",
          "polarity": "USE",
          "strength": "MANDATORY",
          "options": [
            {
              "preset": "POSTGRESQL"
            },
            {
              "preset": "MARIADB"
            }
          ]
        }
      ]
    },
    {
      "component_id": "booking-ui",
      "kind": "FRONT_END",
      "capability_requirements": [
        {
          "kind": "CRUD",
          "strength": "MANDATORY"
        }
      ],
      "technology_constraints": [
        {
          "name": "Require React",
          "technology": "FRAMEWORK",
          "reason": "Receptionists manage the data from a web interface.",
          "polarity": "USE",
          "strength": "MANDATORY",
          "options": [
            {
              "preset": "REACT",
              "version_range": "^18"
            }
          ]
        }
      ]
    }
  ]
}
\end{lstlisting}

\subsection{Generator Matching and Gap Identification}

To be matched against a request, generators must be described in the same terms.
Each generator of the library comes with a \emph{capability description} that uses the vocabulary of the generation request metamodel; together, these descriptions form the capability catalogue of the generator library (Figure~\ref{fig:core-workflow}): the kinds of components it produces, the capabilities it provides for each of them, the technologies it uses (with their category, e.g., framework, persistence library or database engine), and the models it needs as input.
For instance, the web application generator of BESSER would declare that, from a class diagram and a GUI model, it produces a back end with the CRUD and search capabilities on FastAPI and SQLAlchemy, a database layer for the engines that SQLAlchemy supports (among which PostgreSQL and MariaDB), and a React front end with CRUD screens; it would not declare authentication or audit logging.

Matching then proceeds component by component.
A generator is a candidate for a requested component if it produces that kind of component, its input models are available, it uses none of the technologies the request asks to avoid, and it satisfies every mandatory technology constraint with one of the accepted options.
Preferences do not exclude candidates but rank them.
Once a generator is selected, the gaps are what it does not cover: the mandatory capabilities it does not provide, and the requirements and acceptance criteria that are not expressed as capabilities at all.
A component for which no generator is a candidate is a gap as a whole, left entirely to agentic generation.

On the request of Listing~\ref{lst:generation-request-example}, the web application generator is a candidate for the three components: it provides the CRUD capability for the back end and the front end, and meets the FastAPI, React and database constraints.
The two requirements of the request, the confirmation and cancellation of bookings and the rule against overlapping bookings, are not capabilities of the generator, and become the gaps that agentic generation fills.

Describing generators in the same terms as requests makes most of the matching a comparison of two structured descriptions, which can be done deterministically, without an LLM.
An LLM remains useful at the boundaries: to turn natural-language requirements into a structured request (part of the model creation step of Figure~\ref{fig:core-workflow}), and to judge whether a free-text requirement is covered by a capability.
Capability descriptions also let the generator library grow without changing gap analysis: once a new generator declares a capability, requests that need it are no longer gaps.

\section{Extended Workflow for Iterative Development and Generator Extension}
\label{sec:extended-workflow}

Applications are rarely generated once: requirements change, and most of the life of an application is spent evolving it.
The extended workflow applies the core workflow to each change request, and adds a loop through which the generator library grows as the project evolves.
The goal is to increase the share of deterministically generated code over time, reducing the reliance on agentic generation and improving the overall efficiency and maintainability of the application.

\subsection{Iterative development of the application}
\label{subsec:incremental}

Every change request is processed like an initial request, but against the current state of the application.
The modeling agent first updates the models, and the target stack if the request changes it.
Gap analysis follows the same pattern as before but considering only the changed part. 
Nevertheless, the self-assessment of the agent then covers the whole application again, since a change can break requirements that were met before, and alignment keeps the models consistent with the resulting code.

For this to work optimally, the workflow requires that the application can be modified and regenerated \emph{incrementally}, without losing the code produced by previous iterations\footnote{Even more, respecting the code that may have been modified manually afterwards. 
This is a well-known open challenge in model-driven engineering (see the discussion section).}. 
It is an essential property of the method.
If a regeneration discarded the agent's code, every change would require generating it again, at the cost of pure agentic development.
If, on the contrary, the generated code could no longer be regenerated once complemented by the agent, the models would stop being the reference of the application after the first iteration, and every later change would fall to the coding agent alone.
An implementation of the workflow must therefore keep the code written by the coding agent apart from, or reconcilable with, the generated code, so that the models can be changed and the application regenerated at any time.
When a change of the models affects code written by the agent, for instance a renamed or removed class that this code still uses, the affected code must be reported so that agentic generation can adapt it and check the result.

Under this property, many change requests reduce to a change of the models.
Renaming a class or removing an attribute, for instance, is done once in the models, and regeneration propagates the change to the API, the database layer and the screens, whereas a coding agent working without models has to find and update every place where the element appears.

\subsection{Reuse loop: from agentic to deterministic}

The cost of a hybrid application depends on how much of it the generators cover: the parts that the models express are produced deterministically, without LLM cost, while the rest is left to agentic generation, at the cost of pure agentic development.
The reuse loop increases this coverage over time by turning recurring agentic solutions into deterministic generation.

The loop has four steps.
\emph{Detection:} gap analysis records the gaps it sends to agentic generation; a gap that recurs, within a project or across projects, marks the code that agentic generation wrote for it as reusable.
In the hotel booking request of Listing~\ref{lst:generation-request-example}, the confirmation and cancellation of a booking is a state transition rule, and the non-overlapping bookings of a room is a constraint common to all reservation domains.
\emph{Generator extension:} the reusable code is generalized into a new generator, an extension of an existing generator, or a new construct of the modeling language (e.g., generating transition endpoints from a state machine model).
\emph{Validation:} the new generator is checked on the applications where the gap occurred, by regenerating them and running their validation.
\emph{Promotion:} the generator joins the library, and its capabilities are declared in the capability catalogue so that later gap analyses classify the same requests as covered.

The loop can be run by developers, by the coding agent under human supervision, or by a combination of both; in all cases, a human reviews a generator before it joins the library, because a generator is reused far more often than a single piece of generated code.
Improving existing generators is part of the same loop.
A generator whose output differs from its declared capabilities misleads gap analysis, and the coding agent pays for the difference in exploration and retries; fixing such a mismatch in the generator, rather than in the instructions given to the agent, removes this cost for every later request.
As the library grows, a larger share of each request becomes deterministic, so the system becomes cheaper and more reliable the longer it is used.

\section{BESSER Implementation}
\label{sec:implementation}

We implemented the core workflow of Section~\ref{sec:core-workflow} on top of BESSER\footnote{\url{https://github.com/BESSER-PEARL/BESSER}}, an open-source low-code platform built around the B-UML modeling language \citep{alfonso2024besser}.
BESSER already provides the two ingredients that a hybrid approach needs: a library of deterministic generators that consume B-UML models, and a web modeling editor in which the models can be reviewed and edited.

The steps of Figure~\ref{fig:core-workflow} that need an LLM are performed by an agent, which calls the model validators and the generators as tools.
It is available in the public editor\footnote{\url{https://editor.besser-pearl.org}} and as open source\footnote{\url{https://github.com/BESSER-PEARL/modeling-agent}}.

\begin{figure}[htbp]
    \centering
    \includegraphics[width=0.85\linewidth]{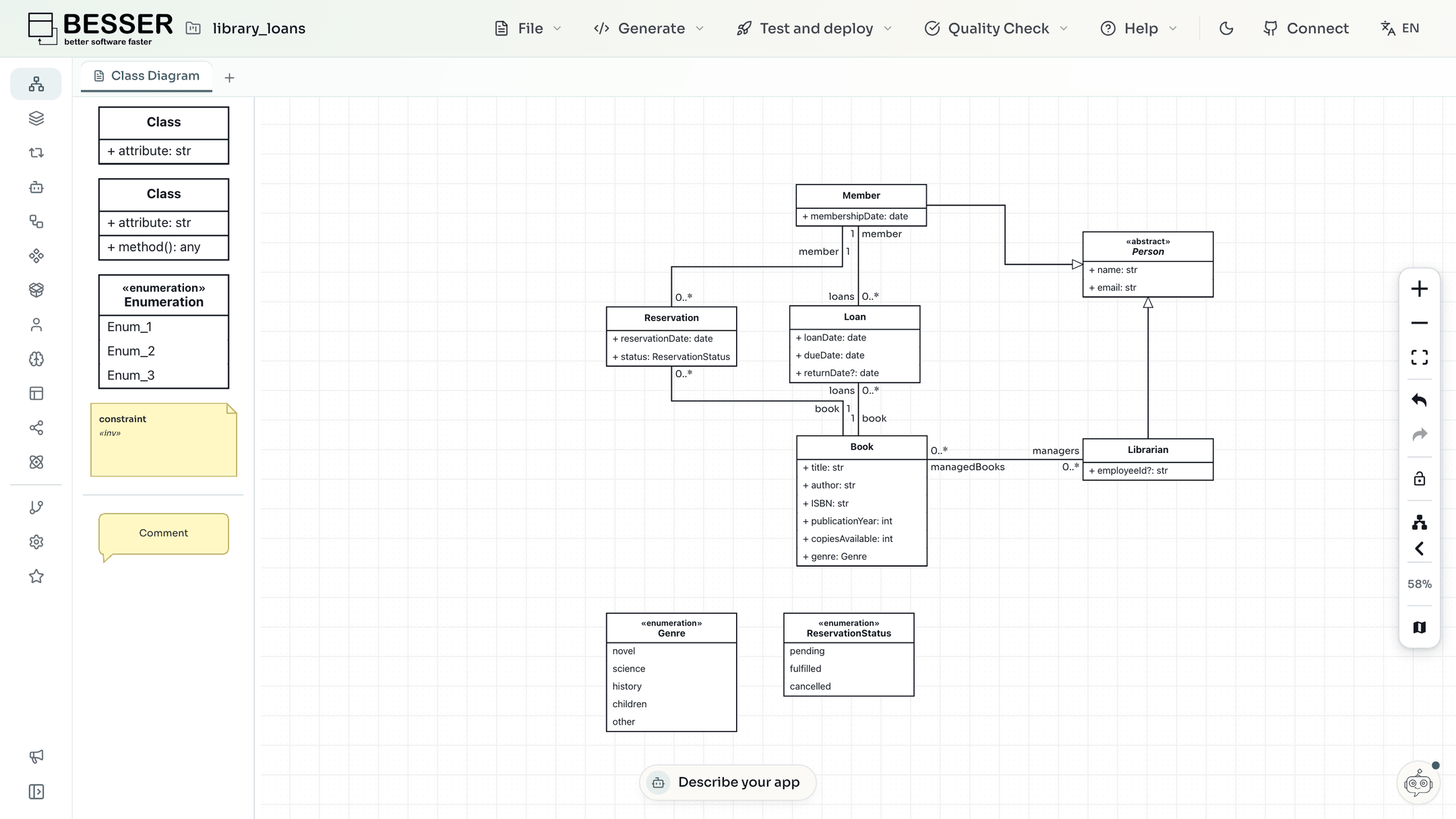}
    \caption{The BESSER web modeling editor with the class diagram of the library loans application, one of the applications of Section~\ref{sec:evaluation}.}
    \label{fig:besser-editor}
\end{figure}

The models that the agent creates or changes are applied to the editor canvas, where the user can review and edit them before anything is generated (Figure~\ref{fig:besser-editor}).
Model validation reports design defects, such as two classes mapped to the same table or a cycle of mandatory associations that makes an object impossible to create, as blockers before any code is generated.
When the models of an application change, the generated files are regenerated and merged with the code written by the agent instead of being rewritten by an LLM, which realizes the incremental regeneration required in Section~\ref{subsec:incremental}.

BESSER also supports the traceability of the whole process, which is important to manage the workflow.
Every run records which code comes from which source.
Each generated file is hashed when the generator writes it, so the final code can be split into three parts: generator output left untouched, generator output completed by the coding agent, and code written by the agent.
Every LLM call also records its tokens and cost.
These two records measure the share of the application that was generated deterministically, and the tokens spent to produce it.

This record of authorship follows the Agent Trace format\footnote{\url{https://agent-trace.dev/}}, which states for every line range whether a generator produced it, the LLM wrote it, or a person edited it between runs.
It ships with the application and its repository, so the share of generated code can be measured on any delivered application, as Section~\ref{sec:evaluation} does.

When enabled, the trace also covers the path from the user's prompt to the code: it links each requirement stated in the prompt to the model elements that realize it, each model element to the code generated from it, and each requirement to the code that implements it.
Traces conform to a traceability metamodel based on W3C PROV\footnote{\url{https://www.w3.org/TR/prov-o/}}, and are stored apart from the models.

These links support the workflow in three ways.
A requirement linked to no model element is one that the models do not cover, which makes the gaps visible before any code is generated.
A link also becomes out of date when its source changes, so after a change of the models, the editor shows which generated code no longer matches them.
Finally, the links help developers understand the application, including the code written by the agent, which the models do not show: starting from a requirement, a developer can find the model elements that realize it and the code that implements it, and see whether this code was generated or written by the agent.

\section{Evaluation}
\label{sec:evaluation}

We do not compare the workflow with other approaches.
Instead, we report what its BESSER realization (Section~\ref{sec:implementation}) achieved on the applications built with it and listed in the \emph{Built with BESSER} catalog\footnote{\url{https://github.com/BESSER-PEARL/Built-with-BESSER}}: how much of each delivered application is produced by deterministic generation.

\subsection{Applications and measure}

We use ten applications of the catalog, whose repositories carry the provenance records of Section~\ref{sec:implementation}.

For each application, we take the code at the head of its repository and credit each non-blank line of source code to the \emph{generator}, for generated lines left untouched, or to the \emph{coding agent}, for the lines it wrote and the generated lines it changed.
We leave out dependency lock files, documentation, the models, BESSER's records, lines edited by hand after the last run, and generated front-end files that no other file imports.
The generic table, form and chart components that the web application generator ships with every application do not depend on the models; we count them apart, as a library the application depends on.

\begin{table}[htbp]
\centering
\caption{Applications built with the workflow. Generator: \emph{full application} (the web application generator of BESSER) generates both the back end and the front end, and is used when the screens are modeled in a GUI model; \emph{back end} is used when there is no GUI model, and the coding agent writes the whole front end. Generated: generator output derived from the models and left untouched. Agent: lines written or changed by the coding agent. Lines of application code at the head of each repository.}
\label{tab:apps}
\small
\begin{tabular}{llrrr}
\toprule
Application & Generator & Generated & Agent & Generated \\
 & & lines & lines & share \\
\midrule
New Year resolutions  & full application & 4,140  & 589    & 88\% \\
Recommendations       & full application & 624    & 338    & 65\% \\
Quiz                  & full application & 3,021  & 3,084  & 49\% \\
Pockindle             & back end         & 1,767  & 1,368  & 56\% \\
Hotel bookings        & back end         & 1,800  & 1,864  & 49\% \\
Teaching videos       & back end         & 3,234  & 3,694  & 47\% \\
Library loans         & full application & 3,562  & 1,682  & 68\% \\
Clinic appointments   & full application & 4,150  & 350    & 92\% \\
Event registration    & full application & 3,775  & 668    & 85\% \\
Warehouse stock       & full application & 4,148  & 286    & 94\% \\
\midrule
Total                 &                  & 30,221 & 13,923 & 68\% \\
\bottomrule
\end{tabular}
\end{table}

\subsection{Results}

Across the ten applications, 68\% of the application code (30,221 of 44,144 lines) is generator output that the coding agent did not change (Table~\ref{tab:apps}).

The share depends mainly on whether the screens were modeled.
When a GUI model was available, the generators produced both the back end and the front end, and 77\% of the code was generated (up to 94\%).
When there was no GUI model, the agent wrote the whole front end, and the share falls to 50\%.

The generated part depends little on the LLM.
We built the same request with two different LLMs, outside Table~\ref{tab:apps}: the number of generated lines was almost the same (2,111 and 2,117), while the number of lines written by the agent changed from 476 to 723.

\subsection{Threats to validity}

The generated share measures how much of each application the generators produced, not how much of it the requirements needed.
A generator may produce a superset of the requested functionality, such as endpoints or screens that no requirement asks for, together with boilerplate code.
The share may therefore overstate the part of the requirements covered by deterministic generation.
A coding agent can also write more code than strictly needed, so the same caution applies to its lines, and lines of code are in any case only an approximation of functionality.
For the generators, this bias can be reduced if gap analysis selects a more specific generator, one that produces only what the request asks for, which requires a generator library with several generators for the same platform.

Our analysis covers only the code of the applications.
The models from which this code is generated also have to be created, mostly by the agent, and the cost of creating and reviewing them is not included.

Finally, the applications come from the catalog of BESSER and some of them were built by the authors, so they may not be representative of other applications.

\section{Discussion and Roadmap}
\label{sec:discussion}

This section discusses what the hybrid approach brings to developers and where its limits are, and then presents a roadmap of future challenges.

\subsection{Benefits and limitations}

\paragraph{Opening the black box.}
With pure agentic development, the code is the only complete description of the application, and understanding what the agent did means reading this code or asking an LLM to explain it.
With the hybrid approach, developers have the models: a class diagram shows in one view the concepts that the agent identified and how they relate.
A wrong cardinality or a missing concept is easier to notice there than across the database and API layers.
The models also reduce what has to be reviewed in the code: once the models are reviewed and the generators are trusted, the attention of developers can go to the code written by the agent.
\citet{cito2025lost} propose to recover models from AI-generated systems to rebuild this understanding; in our workflow, the models exist from the start and the generated code derives from them.

\paragraph{Controlling what the AI produces.}
Generators also give control over how the application is built.
The architecture, the coding conventions, the libraries and the visual style are decided once in the generator templates, instead of being decided again by the LLM in each run.
The generated code then acts as a scaffold for the coding agent, which completes an existing structure and can follow its conventions.
An organization can therefore apply its own standards by adapting its generators, which is more predictable than describing these standards in prompts.

\paragraph{Cost.}
We expect the hybrid approach to save cost mainly in two ways, although measuring these savings goes beyond the scope of this paper.
First, generated code costs no tokens: every line that a generator produces is a line the model does not have to write, and output tokens are the most expensive ones.
Second, generation removes exploration: with pure agentic development, a weaker model compensates for its weaker skills by reading, retrying and checking its own work, and most of this effort disappears when the code comes from a generator.
Both effects grow with the share of the application that the generators cover.

\paragraph{Limitations.}
Obviously, the approach is only as good as its generators.
A generator whose behavior differs from its description misleads gap analysis, and the coding agent pays for the difference in exploration and retries; generators therefore need to be tested and described as carefully as any reusable library.
Requirements that fall outside the modeling languages, such as a bespoke screen layout, are left to agentic generation at the cost of pure agentic development, and an application dominated by such requirements gains little from the approach.
Finally, keeping the models as the reference of the application requires that developers, and agents, change the models rather than the generated code; the incremental regeneration of Section~\ref{subsec:incremental} makes this possible, but the discipline still has to be followed, and model alignment remains a challenge.

\subsection{Roadmap}

To further improve the method and mitigate its limitations, we see the following challenges.

\paragraph{Routing.}
The workflow already routes work between deterministic generation and agentic generation.
The part left to the LLM can itself be routed between models of different strength and cost.
Once generators produce most of the application, a weaker model may be sufficient for much of the remaining work; a stronger model could then be reserved for the gaps that need it, such as intricate business rules or integrations, while model creation and simple gaps go to a cheaper model.
Gap analysis provides the information for this decision, since it identifies each gap before any code is written.
Routing at a fine granularity has a coordination cost, however, and it pays off only when the delegated tasks are large enough to absorb it.

\paragraph{Generator variants.}
A library can offer several generators for the same kind of component, on different platforms or with different trade-offs: richer generated code against simpler code, the conventions of one framework against another, or performance against portability.
The preferences of the generation request (Section~\ref{sec:formalizing-gap-analysis}) then select among them, and the choice affects cost: a generator that matches the request closely leaves fewer gaps, whereas a generator that produces much more than requested increases the surface to review and maintain.
The more generators the library offers, the more specific the generator that gap analysis can select.
Several generators for the same platform, each with its own trade-off, for instance a minimal generator that produces only the requested components next to a complete one that adds search, pagination and administration screens, let gap analysis select the one that best fits the request.
This limits the generated code that no requirement asks for, which is free to generate but not free to review and maintain, and it also reduces the overestimation of the generated share discussed in the threats to validity of Section~\ref{sec:evaluation}.

\paragraph{A marketplace for agents and generators.}
A community-driven approach could publish agents and generators in a shared marketplace, 
rate them and describe their experience with them on specific projects.
Then, when choosing a coding agent, a developer might look for reports on past usages instead of selecting it only based on its 
supposed capabilities. 
Similarly, agents could also use reviews and available feedback to choose among generators (and generators variants) that meet the technical requirements of a request.

\paragraph{Model alignment.}
The iterative version of the BESSER method relies on continuous alignment between the models and the code produced by the agent, 
ensuring that changes made by the agent are reflected in the models and that regeneration preserves these changes.
This round-trip engineering challenge \citep{hettel2008model} is well-known and common to all model-based approaches 
but it is even more challenging in the context of hybrid agentic development, where the agent can introduce more unexpected changes and the changes themselves may be disregarded later on.
Agents also tend to change the code directly rather than the models, even when the change could be expressed in the models, which makes alignment essential.  
Our traceability support is a step in this direction.

\paragraph{Thorough evaluation.}
While, in general, the hybrid approach is beneficial, we need to empirically validate its advantages and identify any limitations, 
especially for complex applications with many gaps and recurring patterns.
We plan to compare the hybrid workflow with pure agentic development on the same requirements, measuring token consumption, the correctness of the resulting applications and the variability of both measures across runs and LLMs.
The reuse loop and the alignment step also remain to be evaluated.
For the reuse loop, we can measure how often a generator derived from a recurring solution covers the same gap in subsequent applications.
Validation should also involve human studies. 
For instance, to assess how much the models help developers understand and control an application built by an agent, we could compare how well developers explain its behavior and guide the agent through a change with and without access to the models.

\paragraph{BESSER self-improvement.}
The reuse loop of Section~\ref{sec:extended-workflow} is key to improve the long-term adoption of the method. 
The more projects we apply BESSER to, the more opportunities we have to identify recurring patterns and improve the generators accordingly.
But we can go even further and apply the method to BESSER itself. 
By bootstrapping new features of BESSER with a specialized BESSER instance, we can iteratively enhance its capabilities based on the feedback we get from other projects and our own experience
and ensure that improvements are then beneficial for any future project.

\section{Related Work}
\label{sec:related-work}

We highlight two main groups of related works, research applying LLMs to software modeling and other proposals of hybrid approaches combining low-code and agentic development.

\subsection{LLMs for Software Modeling}

With the growing interest and adoption of Large Language Models (LLMs) and their rapid update and iteration, the application of LLMs to solve domain modeling problems has also advanced significantly.
What began with straightforward single-shot prompting has now evolved into the exploitation of more sophisticated prompting techniques, such as decomposing the modeling process into smaller tasks \citep{arulmohan2023extracting,bragilovski2025leveraging,chen2024singleprompt,prokop2025enhancing,silva2025treeofthoughts,yang2024multistep}, assigning specialized roles to LLMs to allow collaborative co-creation \citep{silva2025treeofthoughts,kourani2025evaluating,lin2025mao}, and incorporating self-reflections \citep{silva2025treeofthoughts,gorgen2024enterprise,neuberger2025universal}.
To achieve the best results from LLM-assisted domain modeling, a human still needs to be in the loop to clarify domain intent and refine the generated models \citep{silvamercado2026collaborative}.

These studies inform the model creation phase of our workflow (Section~\ref{sec:core-workflow}), in which an agent derives application models from natural-language requirements.
Their focus on creating and refining models leaves the subsequent phases of gap analysis, code generation, and application validation outside their scope.

\subsection{Hybrid Agentic Low-Code Application Generation}
\label{subsec:hybrid-related-work}

The idea of combining low-code and agentic development in some type of hybrid approach is not new.
Several position papers have started to discuss potential ways to combine the two (see, for instance, \citealp{cabot2026vibe,cabot2026aligning}) in order to get the best of both worlds:
a trustworthy development approach with flexibility to integrate a more interactive iterative approach.
Similarly, \citet{cito2025lost} argue that models should be reverse-engineered from AI-generated systems, and they can be used to rebuild understanding of the system and refined to guide further growth.

The common idea is that agents could benefit from more precise input requirements (in the form of software specifications) and from deterministic and validated code generators to partially achieve their goal, guaranteeing a certain level of quality and compliance with standards (e.g., accessibility).

While these papers propose some interesting conceptual frameworks, they do not actually empirically validate that the integration is indeed beneficial.
Empirical assessment of such benefits is still limited.
\citet{agentfilling} let LLM agents fill the regions that a generator leaves open in the code, and reach up to 93.21\% functional accuracy over 32 test configurations.
\citet{he2025hybridapproachemfcode} complete the output of a template-based generator with an LLM, and obtain more functionally correct code than LLM-only baselines on twenty code generation tasks.
At the level of complete applications, \citet{hofmann2026lowcodeaiassistants} present a case study where the same application was developed by multiple teams over 13 weeks using LCPs, LCPs with AI integration, or AI-assisted development.
Their results suggest that LCPs with integrated AI enhance the efficiency and predictability of development compared to traditional LCPs and pure AI-assisted development.

These hybrid proposals explore how low-code and agentic development can be integrated, but leave open practical decisions such as how to determine which parts of a request existing generators can cover.
Our workflow makes these decisions explicit by matching structured generation requests against generator capabilities, and defines how reusable agent solutions can extend generator coverage in later iterations.

Our workflow is more flexible than the agentic gap filling of \citet{agentfilling}, where the authors propose to complement the models with explicit prompts.
Deterministic generators process the models, while agents process the prompts.
Both are fully separated, and no deterministic approach is attempted for the processing of the prompts.
In contrast, we start from pure natural-language requirements, and gap analysis decides which parts will ultimately be handled by each component.
The approach of \citet{he2025hybridapproachemfcode} is even more limited, as it requires an existing model together with the requirements, and the LLM is only used to complete the methods that the generator leaves unimplemented.

\section{Conclusion}
\label{sec:conclusion}

We presented a workflow for hybrid agentic low-code development, in which the application models determine what is generated deterministically, and a coding agent implements only what the models and the generators cannot cover.
Gap analysis makes this division explicit by matching a generation request, conforming to the metamodel we defined, against the capabilities that the generators declare.
The models also open the black box of agentic development: they let developers understand and control what has been built without reading all the code.
The extended workflow applies the same steps to every change request, and its reuse loop turns recurring agentic solutions into generators, so that the deterministic part of the applications grows over time.

The realization of the workflow in BESSER shows that the approach is practical: 68\% of the code of ten applications was generated deterministically.
However, several challenges remain before the potential of hybrid agentic low-code development is fully realized.
We plan to start working on those discussed in Section~\ref{sec:discussion}.

\section*{Acknowledgments}
This work is supported by the Luxembourg National Research Fund (FNR) PEARL program, grant agreement 16544475.

\bibliographystyle{unsrtnat}
\bibliography{references}  

\end{document}